%% file: mainArxiv.tex
\documentclass[11pt,english]{article}
\usepackage{amsmath,amssymb,amsthm}
\usepackage{multicol}
\usepackage[margin=1in]{geometry}
\usepackage{graphicx,color}
\usepackage{enumitem}
\usepackage{fullpage}
\usepackage{tcolorbox}
\usepackage{babel}
\usepackage{wrapfig}
\usepackage{MnSymbol}
\usepackage{mdframed}
\usepackage{mathtools}
\usepackage{floatrow}
\usepackage{multirow}
\usepackage[table]{xcolor}
\usepackage{lineno}

\usepackage[ruled,linesnumbered,vlined]{algorithm2e}
\usepackage{tablefootnote}
\usepackage{thm-restate}
\usepackage{bbding}
\usepackage{pifont}
\usepackage{nicefrac}
\usepackage{xspace}
\usepackage{tikz}
\usetikzlibrary{arrows.meta}
\renewcommand{\arraystretch}{1.2}

\definecolor{Darkblue}{rgb}{0,0,0.4}
\definecolor{Brown}{cmyk}{0,0.61,1.,0.60}
\definecolor{Purple}{cmyk}{0.45,0.86,0,0}
\definecolor{Darkgreen}{rgb}{0.133,0.543,0.133}

\usepackage[numbers,sort&compress]{natbib}
\usepackage[colorlinks,linkcolor=Darkblue,filecolor=blue,citecolor=blue,urlcolor=Darkblue,pagebackref]{hyperref}
\usepackage[nameinlink]{cleveref}

\usepackage{booktabs}
\usepackage{tabularx}
\usepackage{amsmath,graphicx,tikz}
\usetikzlibrary{arrows.meta}

\newcommand{\namedref}[2]{\hyperref[#2]{#1~\ref*{#2}}}
\newcommand{\propref}[1]{\hyperref[#1]{property~(\ref*{#1})}}

\newtheorem{lemma}{Lemma}

\newtheorem{claim}{Claim}

\crefname{claim}{Claim}{Claims}
\crefname{observation}{Observation}{Observations}

\newcommand{\cC}{\mathcal{C}}

\definecolor{forestgreen}{rgb}{0.13, 0.55, 0.13}

\SetCommentSty{mycommfont}

\definecolor{BrickRed}{rgb}{.72,0,0}
\definecolor{DefinitionViolet}{HTML}{8000C8}

\def\EMPH#1{\emph{\textcolor{BrickRed} {#1}}}
\newcommand{\brick}[1]{{\color{BrickRed}#1}}

\DeclareMathAlphabet{\mathpzc}{OT1}{pzc}{m}{it}
\newcommand{\etal}{{\em et al. \xspace}}

\newlength{\dhatheight}

\newcommand {\ignore} [1] {}

\newcommand{\initOneLiners}{%
  \setlength{\itemsep}{0pt}
  \setlength{\parsep }{0pt}
  \setlength{\topsep }{0pt}
}

\title{Optimal Tournament Dilation and Sparse Oriented Spanners}
\author{Arnold Filtser\thanks{%
  \protect\parbox[t]{0.79\linewidth}{%
    Arnold Filtser and Alon Spector were supported by the ISRAEL SCIENCE FOUNDATION
    (grant Nos.~1042/22 and~2021/26).
    Funded by the European Union (ERC, NonMetEmbed, 101301875).
    Views and opinions expressed are however those of the author(s) only and do not
    necessarily reflect those of the European Union or the European Research Council.
    Neither the European Union nor the granting authority can be held responsible
    for them.}%
  \hfill
  \protect\parbox[t]{0.15\linewidth}{%
    \vspace{0pt}%
    \protect\includegraphics[width=\linewidth]{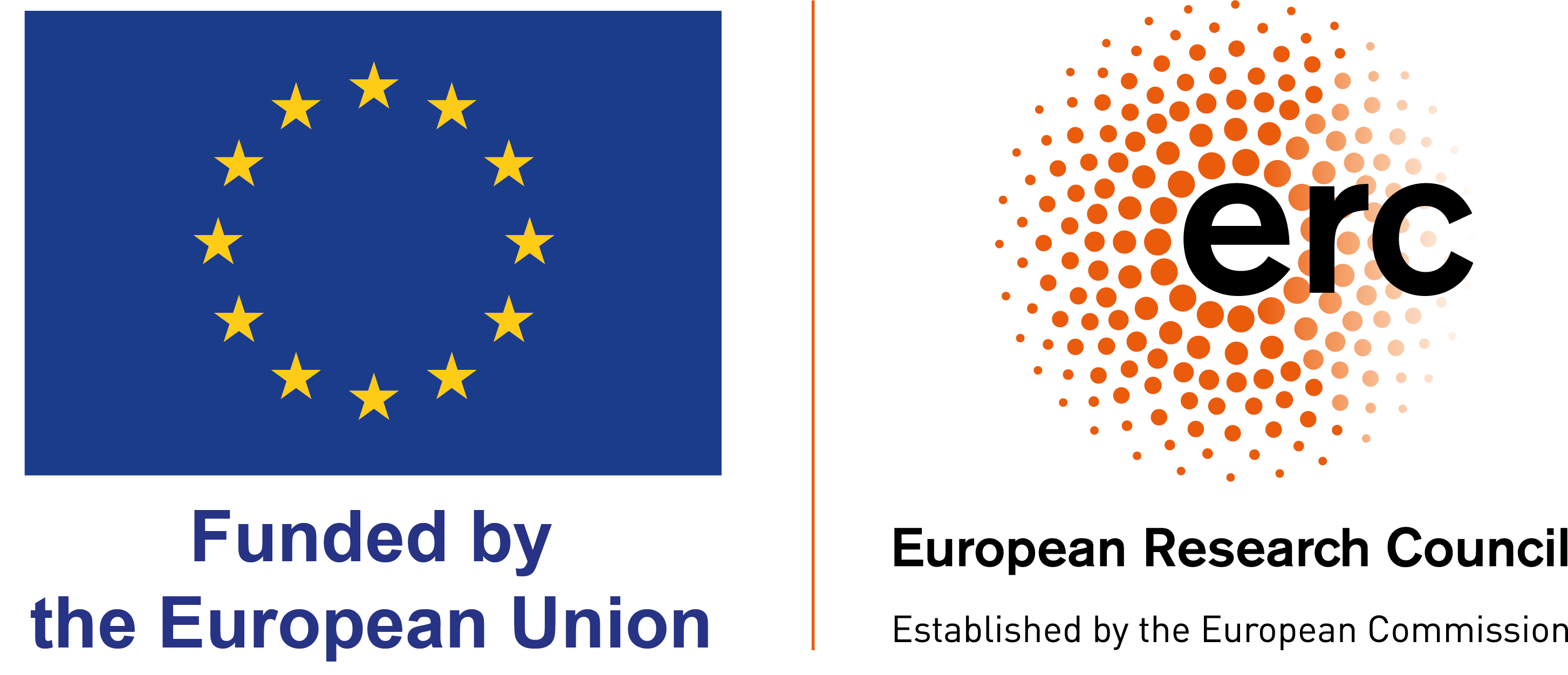}}}\\
  {\small Bar-Ilan University}\\
  {\small\href{mailto:arnold.filtser@biu.ac.il}{\texttt{arnold.filtser@biu.ac.il}}}
  \and Alon Spector\footnotemark[1]\\
  {\small Bar-Ilan University}\\
  {\small\href{mailto:alon.spector@biu.ac.il}{\texttt{alon.spector@biu.ac.il}}}}
\date{December 2026}

\begin{document}
\maketitle

\begin{abstract}
Designing sparse networks with one-way links requires choosing
directions that allow short round trips between every pair
of vertices.
Oriented spanners capture this problem in metric spaces,
with edge weights given by the metric and at most one directed
edge between any two points.
Their oriented dilation is the maximum, over all pairs,
of the ratio between the minimum weight of a directed closed
walk through the pair and the minimum weight of a triangle
containing it.

We give a deterministic polynomial-time construction of
a tournament with oriented dilation at most $3/2$ for every
finite metric space.
This improves the previous upper bound of $5/3$ and matches
the known lower bound, which already holds for a four-point
metric space of constant doubling dimension.
Thus, our construction achieves the optimal dilation guarantee
for general metric spaces.
Our tournament construction also yields sparse oriented
spanners in general metric spaces and in metrics of bounded
doubling dimension.
\end{abstract}

\input{Intro}
\input{Preliminaries}

\input{Optimal-Tournament-Dilation}

\input{Sparse-Oriented-Spanners}

\bibliographystyle{alpha-citet}
\bibliography{DAGbib}

\end{document}

%% file: Intro.tex
\section{Introduction}
\label{sec:introduction}
Spanners are sparse graphs that approximately preserve the
pairwise distances of an underlying graph or metric space.
They capture a fundamental tradeoff in network design:
reducing the number of links while keeping routes short.
Spanners have been extensively studied for decades in
general graphs~\cite{peleg-schaeffer-1989,althofer-et-al-1993,
baswana-sen-2007,ahmed-et-al-2020},
Euclidean spaces~\cite{arya-et-al-1995,callahan-kosaraju-1995,
gudmundsson-et-al-2002,narasimhan-smid-2007,le-solomon-2019},
and metrics of bounded doubling dimension~\cite{chan-et-al-2005,
har-peled-mendel-2006,borradaile-et-al-2019,filtser-solomon-2020}.

In some applications, individual links must be one-way, even though reachability in both directions is desirable. For example, making narrow passages one-way can simplify collision avoidance for robots in a warehouse, while space constraints may require one-way streets in road networks. In these settings, the choice of directions affects the detours needed to travel from one location to another and return. These examples motivate the study of oriented spanners, introduced by Buchin, Gudmundsson, Kalb, Popov, Rehs,
van Renssen, and Wong~\cite{oriented-spanners-esa23}. 

Given a metric space describing the travel costs between points, the goal is to choose which connections to establish and how to orient them, so that the resulting network is sparse and supports short round trips between every pair of points.

Roundtrip distances have been extensively studied in the context
of routing and spanners~\cite{cowen-wagner-2000,
roditty-thorup-zwick-2008,pachocki-et-al-2018,
cen-duan-gu-2020,chechik-lifshitz-2021,
harbuzova-et-al-2024,chechik-lifshitz-2026}.
In the \EMPH{roundtrip spanner} problem, the input is a weighted
digraph $\overrightarrow{G}$, and the goal is to find a sparse
subdigraph $\overrightarrow{H}$ that approximately preserves
its roundtrip distances, namely the sum of the shortest-path
distances in the two directions.
The arc directions are fixed, and both opposite arcs between
a pair of vertices may be retained if present in the input.
Without a sparsity requirement, taking
$\overrightarrow{H}=\overrightarrow{G}$ gives stretch $1$.
For oriented spanners, by contrast, the input is a metric space,
and both the connections and their directions are chosen as
part of the construction, with at most one arc between any
two points.
Choosing directions that guarantee short round trips is therefore
central to the problem, even when the number of arcs is unrestricted.

In the navigation applications discussed above, travel costs are not necessarily
Euclidean distances. In the presence of obstacles, the relevant
distance between two stations is the length of a shortest path
connecting them while avoiding the obstacles.

These distances define a geodesic metric.
In particular, Kisfaludi-Bak and Theocharous~\cite{kisfaludi-bak-theocharous-2025} showed
that any finite metric space can be realized, with distortion
arbitrarily close to $1$, by geodesic distances among points
in $\mathbb{R}^3$ amid obstacles.
This motivates studying oriented spanners in general metric
spaces, encompassing navigation settings in which distances
are determined by the surrounding environment and its obstacles.

The orientation constraint can force arbitrarily large detours relative to the distance between two points.
Following Buchin \etal \cite{oriented-spanners-esa23}, we therefore compare the weight of a shortest directed closed walk through the two points with the minimum weight of a triangle containing them.
By the triangle inequality, this is also the minimum weight of a simple cycle containing them in the complete undirected graph on the point set.

Formally, let $(P,d)$ be a metric space, and let
$\overrightarrow{G}$ be an oriented graph on $P$ with edge weights
given by $d$.
For distinct $u,v\in P$, let \EMPH{$\Delta^*_{u,v}$} denote a triangle
of minimum weight containing $u$ and $v$, and let
\EMPH{$W_{\overrightarrow{G}}(u,v)$} denote a directed closed walk
of minimum weight through them in $\overrightarrow{G}$.
The \EMPH{oriented dilation} of $\overrightarrow{G}$ is
\[
    \brick{\operatorname{odil}(\overrightarrow{G})}
    :=
    \max_{\substack{u,v\in P\\u\ne v}}
    \frac{|W_{\overrightarrow{G}}(u,v)|}
         {|\Delta^*_{u,v}|}.
\]
For $t\ge1$, we call $\overrightarrow{G}$ an
\EMPH{oriented $t$-spanner} of $(P,d)$ if
$\operatorname{odil}(\overrightarrow{G})\le t$.

Buchin \etal~\cite{oriented-spanners-esa23} introduced the model and showed
that every metric space admits a tournament, namely an orientation
of the complete graph, with oriented dilation at most $2$.

Subsequently, Buchin, Kalb, Maheshwari, Odak, Rehs, Smid, and Wong
~\cite{computing-oriented-spanners-socg25}
used a well-separated pair decomposition (WSPD) to select
a sparse collection of triangles, and then oriented the graph
formed by their edges.
This yielded oriented $(2+\varepsilon)$-spanners for Euclidean
point sets with a linear number of edges for fixed dimension
and $\varepsilon$.

Recently, Bhore, Biniaz, Buchin, De Carufel, Kalb, Maheshwari,
Odak, Rehs, and Smid~\cite{sparse-oriented-spanners-esa26}
improved the tournament dilation bound to $5/3$ for general
metric spaces.
They also established a general reduction from tournaments
to sparse oriented spanners.
Given a tournament whose oriented dilation is at most $t$,
witnessed by directed cycles with a constant number of edges,
their reduction extracts an oriented $(t+\varepsilon)$-spanner.
The reduction applies independently of how the tournament
is constructed and uses a WSPD to select a small collection
of witness cycles.
Applying it to their tournament yielded oriented
$(5/3+\varepsilon)$-spanners with a linear number of edges
in metrics of constant doubling dimension $D$%
\footnote{A metric space $(X,d_X)$ has doubling dimension
at most $D$ if, for every $r>0$, every ball of radius $2r$
can be covered by at most $2^D$ balls of radius~$r$.
The $d$-dimensional Euclidean space has doubling dimension
$\Theta(d)$.\label{foot:doubling}},
for fixed $\varepsilon$.

Buchin, Kalb, Rehs, and Schulz~\cite{buchin-et-al-eurocg24} provided a lower bound, showing that no oriented dilation
below $3/2$ can be guaranteed for all metric spaces, even on
four points and without a restriction on the number of edges;
see Figure~\ref{fig:tournament-lower-bound} for the details of this lower bound.
\footnote{The instance of the $3/2$ lower bound of \cite{buchin-et-al-eurocg24} is non-Euclidean. 
For Euclidean point sets, 
Buchin \etal~\cite{oriented-spanners-esa23} provided a lower bound of $2\sqrt{3}-2\approx1.4641$ which is realized by a set of four points in the plane.}
The known bounds left a gap
between the lower bound $3/2$ \cite{buchin-et-al-eurocg24} and the upper bound $5/3$ \cite{sparse-oriented-spanners-esa26}.

\input{tournament-lower-bound}

We close this gap by showing that every metric space admits
a tournament of oriented dilation at most $3/2$.
This improves the previous upper bound of $5/3$ and matches
the lower bound, determining the optimal oriented dilation
that can be guaranteed for all metric spaces.
Our construction is deterministic and runs in polynomial time.

\begin{restatable}{theorem}{tournamentthreehalves}
\label{thm:tournament-three-halves}
Every metric space $(P,d)$ admits a tournament
$\overrightarrow{K}_P$ satisfying
$\operatorname{odil}(\overrightarrow{K}_P)\le \frac32$. \\
Moreover, for every pair of distinct points $u,v\in P$,
there is a witness cycle $C$ containing the arc between
them such that $|E(C)|\le 4 \ \text{and}\ |C|\le \frac32|\Delta^*_{u,v}|$.
The tournament can be
constructed deterministically in polynomial time.
\end{restatable}

The guarantee that each pair has a witness cycle with at most
four edges also allows us to obtain sparse oriented spanners.
For general metric spaces, we give a reduction from undirected
spanners of weighted graphs to oriented spanners.
Combining this reduction with the classical greedy spanner
construction of Alth\"ofer, Das, Dobkin, Joseph, and
Soares~\cite{althofer-et-al-1993} yields the following.

\begin{restatable}{corollary}{generalmetricspanners}
\label{cor:general-metric-spanners}
For every integer $k\ge1$, every $n$-point metric space $(P,d)$
admits an oriented $(3k-\frac32)$-spanner with
$O(n^{1+1/k})$ arcs.
Such a spanner can be constructed deterministically in
polynomial time.
\end{restatable}

For metrics of bounded doubling dimension, we can obtain
linear-size oriented spanners for fixed $\varepsilon$ while
keeping the dilation within $\varepsilon$ of the optimal
general-metric bound of $3/2$.
Combining our tournament with the WSPD-based sparsification
theorem of Bhore \etal~\cite{sparse-oriented-spanners-esa26}
yields the following.

\begin{restatable}[Doubling metrics]{corollary}{doublingmetricspanners}
\label{cor:doubling-metric-spanners}
Let $(P,d)$ be an $n$-point metric space of doubling
dimension $D$.
For every $0<\varepsilon<1$, there is an oriented
$(3/2+\varepsilon)$-spanner of $(P,d)$ with
$(1/\varepsilon)^{O(D)}n$ arcs.
\end{restatable}

This improves the previous dilation bound of
$5/3+\varepsilon$ to $3/2+\varepsilon$, while preserving
the same asymptotic bound on the number of arcs.
For fixed $D$ and $\varepsilon$, the resulting spanner
has linear size.
In particular, for point sets in $\mathbb{R}^d$ with fixed $d$,
we obtain oriented $(3/2+\varepsilon)$-spanners with
$O(\varepsilon^{-d}n)$ arcs.

Table~\ref{tab:oriented-spanner-bounds} summarizes previous
and new bounds on oriented dilation and the number of arcs.

\input{Orinted-dilation-table}

\paragraph*{Technical overview.}
The original tournament construction of Buchin \etal
\cite{oriented-spanners-esa23} achieves oriented dilation $2$
by greedily processing triangles in increasing order of weight.
The construction of Bhore \etal \cite{sparse-oriented-spanners-esa26} improved this bound
to $5/3$ using a greedy strategy that prioritizes lighter
edges and orients adjacent triangles consistently.
Their analysis involves a detailed case distinction based
on the order in which edges receive their directions
and on their relative weights.

The difficulty in attaining the optimal bound lies in the
interaction between orientation choices for different pairs.
Orienting one cycle can block short cycles needed by other
pairs, while all choices must jointly guarantee short
round trips.
Even when the triangle inequality permits a shortcut without
increasing the weight, the shortcut edge may already be
oriented in the opposite direction.
Moreover, combining existing witness cycles can increase
the number of edges.
Bounding the weight of the resulting cycle alone therefore
does not ensure that it belongs to the family processed
by the algorithm.

Our key insight is that these obstructions can be handled
using compatible cycles with at most four edges while
maintaining the required weight bound.
A shortcutting argument that respects previously assigned
directions allows the analysis to remain within this family
of cycles throughout the construction.
Perhaps surprisingly, this insight leads to a simple and
natural extension of the original approach:
Algorithm~\ref{alg:tournament-greedy} processes all cycles
with three or four edges in a single order, from smallest
to largest weight, and orients each cycle whenever this
can be done without changing previously assigned directions.
This uniform rule achieves the optimal oriented dilation
of $3/2$ while also providing the short witness cycles
used later to construct sparse oriented spanners.

To obtain such spanners in general metric spaces,
we introduce the \emph{triangle-weighted graph} $K_\Delta$,
the complete undirected graph on $P$ in which each edge $uv$
has weight $|\Delta^*_{u,v}|$.
We construct an undirected spanner of $K_\Delta$ and retain,
for each selected edge, all arcs of its witness cycle
in our tournament.
Since each witness cycle contains at most four edges,
the resulting oriented graph has at most four times as many
arcs as the undirected spanner has edges.
These triangle weights, together with the witness-cycle
guarantee, ensure that the resulting oriented dilation
is at most $3/2$ times the stretch of the undirected spanner.

\paragraph*{Concurrent work.}
We submitted this paper to SoCG~2027 on December~3, 2026.
On December~6, Bhore \etal posted the full version~\cite{BBBCKMORS26}
of their ESA~2026 paper~\cite{sparse-oriented-spanners-esa26} on arXiv.
The full version gives a new algorithm that constructs a tournament
of oriented dilation at most $3/2$ in every finite metric space.
Our \Cref{alg:tournament-greedy} and Algorithm~1 of~\cite{BBBCKMORS26}
use essentially the same greedy rule.
Our algorithm is simpler to describe, and our proof of the dilation
bound is more direct because it avoids the auxiliary notion of admissibility.
Bhore \etal give a faster implementation that runs in $O(n^3\log n)$ time.

%% file: tournament-lower-bound.tex
\begin{figure}[t]
    \centering
    \resizebox{\linewidth}{!}{%
\begin{tikzpicture}[x=1cm,y=1cm,font=\small,
    lbbase/.style={draw=lbgray,line width=0.6pt},
    lbcycle/.style={draw=lbblue,line width=1.1pt},
    lbtriangle/.style={draw=lbamber,line width=1.1pt},
    lbarrow/.style={-{Latex[length=4pt,width=3pt]},shorten <=2.5pt,shorten >=3pt},
    lbpoint/.style={circle,fill=black,inner sep=1.7pt},
    lbmarked/.style={circle,draw=lbamber,fill=white,line width=1.1pt,inner sep=2pt}]
\definecolor{lbblue}{HTML}{245F97}
\definecolor{lbamber}{HTML}{B86A19}
\definecolor{lbgray}{HTML}{A5AAB2}
\path[use as bounding box] (-0.35,-1.25) rectangle (11.65,3.45);
\begin{scope}[xshift=0cm]
\coordinate (a) at (0,0);
\coordinate (b) at (2.9,0);
\coordinate (c) at (1.45,2.6);
\coordinate (o) at (1.45,0.85);
\node at (1.45,3.25) {(a) Metric};
\fill[lbamber!12] (a) -- (b) -- (o) -- cycle;
\draw[lbbase] (a) -- (c);
\draw[lbbase] (b) -- (c);
\draw[lbbase] (c) -- (o);
\draw[lbtriangle] (o) -- (a);
\draw[lbtriangle] (o) -- (b);
\draw[lbtriangle] (a) -- (b);
\node[text=black!65,fill=white,inner sep=1.1pt,font=\footnotesize] at (0.53,1.36) {$ 2 $};
\node[text=black!65,fill=white,inner sep=1.1pt,font=\footnotesize] at (2.37,1.36) {$ 2 $};
\node[text=black!65,fill=white,inner sep=1.1pt,font=\footnotesize] at (1.62,1.72) {$ 1 $};
\node[text=lbamber,fill=white,inner sep=1.1pt,font=\footnotesize] at (0.67,0.54) {$ 1 $};
\node[text=lbamber,fill=white,inner sep=1.1pt,font=\footnotesize] at (2.23,0.54) {$ 1 $};
\node[text=lbamber,fill=white,inner sep=1.1pt,font=\footnotesize] at (1.45,0.13) {$ 2 $};
\node[lbmarked] at (a) {};
\node[lbmarked] at (b) {};
\node[lbpoint] at (c) {};
\node[lbpoint] at (o) {};
\node at (-0.14,-0.18) {$ a $};
\node at (3.04,-0.18) {$ b $};
\node at (1.45,2.84) {$ c $};
\node at (1.45,0.61) {$ o $};
\node at (1.45,-0.66) {Minimum triangle};
\node at (1.45,-1.02) {$|\Delta^*_{a,b}|=1+1+2=4$};
\end{scope}
\begin{scope}[xshift=4.2cm]
\coordinate (a) at (0,0);
\coordinate (b) at (2.9,0);
\coordinate (c) at (1.45,2.6);
\coordinate (o) at (1.45,0.85);
\node at (1.45,3.25) {(b) $a\to c$};
\draw[lbcycle,lbarrow] (o) -- (a);
\draw[lbbase,lbarrow] (o) -- (b);
\draw[lbcycle,lbarrow] (c) -- (o);
\draw[lbcycle,lbarrow] (a) -- (b);
\draw[lbcycle,lbarrow] (b) -- (c);
\draw[lbbase,lbarrow] (a) -- (c);
\node[text=lbblue,fill=white,inner sep=1.1pt,font=\footnotesize] at (0.67,0.54) {$ 1 $};
\node[text=black!65,fill=white,inner sep=1.1pt,font=\footnotesize] at (2.23,0.54) {$ 1 $};
\node[text=lbblue,fill=white,inner sep=1.1pt,font=\footnotesize] at (1.62,1.72) {$ 1 $};
\node[text=lbblue,fill=white,inner sep=1.1pt,font=\footnotesize] at (1.45,0.13) {$ 2 $};
\node[text=lbblue,fill=white,inner sep=1.1pt,font=\footnotesize] at (2.37,1.36) {$ 2 $};
\node[text=black!65,fill=white,inner sep=1.1pt,font=\footnotesize] at (0.53,1.36) {$ 2 $};
\node[lbmarked] at (a) {};
\node[lbmarked] at (b) {};
\node[lbpoint] at (c) {};
\node[lbpoint] at (o) {};
\node at (-0.14,-0.18) {$ a $};
\node at (3.04,-0.18) {$ b $};
\node at (1.45,2.84) {$ c $};
\node at (1.45,0.61) {$ o $};
\node at (1.45,-0.66) {$ a\to b\to c\to o\to a $};
\node at (1.45,-1.02) {$\text{weight }2+2+1+1=6$};
\end{scope}
\begin{scope}[xshift=8.4cm]
\coordinate (a) at (0,0);
\coordinate (b) at (2.9,0);
\coordinate (c) at (1.45,2.6);
\coordinate (o) at (1.45,0.85);
\node at (1.45,3.25) {(c) $c\to a$};
\draw[lbbase,lbarrow] (o) -- (a);
\draw[lbbase,lbarrow] (o) -- (b);
\draw[lbbase,lbarrow] (c) -- (o);
\draw[lbcycle,lbarrow] (a) -- (b);
\draw[lbcycle,lbarrow] (b) -- (c);
\draw[lbcycle,lbarrow] (c) -- (a);
\node[text=black!65,fill=white,inner sep=1.1pt,font=\footnotesize] at (0.67,0.54) {$ 1 $};
\node[text=black!65,fill=white,inner sep=1.1pt,font=\footnotesize] at (2.23,0.54) {$ 1 $};
\node[text=black!65,fill=white,inner sep=1.1pt,font=\footnotesize] at (1.62,1.72) {$ 1 $};
\node[text=lbblue,fill=white,inner sep=1.1pt,font=\footnotesize] at (1.45,0.13) {$ 2 $};
\node[text=lbblue,fill=white,inner sep=1.1pt,font=\footnotesize] at (2.37,1.36) {$ 2 $};
\node[text=lbblue,fill=white,inner sep=1.1pt,font=\footnotesize] at (0.53,1.36) {$ 2 $};
\node[lbmarked] at (a) {};
\node[lbmarked] at (b) {};
\node[lbpoint] at (c) {};
\node[lbpoint] at (o) {};
\node at (-0.14,-0.18) {$ a $};
\node at (3.04,-0.18) {$ b $};
\node at (1.45,2.84) {$ c $};
\node at (1.45,0.61) {$ o $};
\node at (1.45,-0.66) {$ a\to b\to c\to a $};
\node at (1.45,-1.02) {$\text{weight }2+2+2=6$};
\end{scope}
\end{tikzpicture}
}
\caption{The four-point lower bound.
(a) The metric and a minimum-weight triangle through $a,b$
(orange). Edge labels specify the metric distances.
In any orientation, at least two edges incident to $o$ point
both toward or both away from $o$.
Label their leaf endpoints $a$ and $b$.
The triangle $aob$ is therefore not a directed cycle.
Every directed cycle through $a,b$ must consequently also
visit $c$ and has weight $6$, whereas $|\Delta^*_{a,b}|=4$.
Panels (b) and (c) show the two possible strongly connected
orientations, up to permuting the leaves and reversing all arcs.
In each case, a shortest directed closed walk through $a,b$
is highlighted in blue.
Orientations that are not strongly connected fail to admit
a round trip for some pair.}
    \label{fig:tournament-lower-bound}
\end{figure}
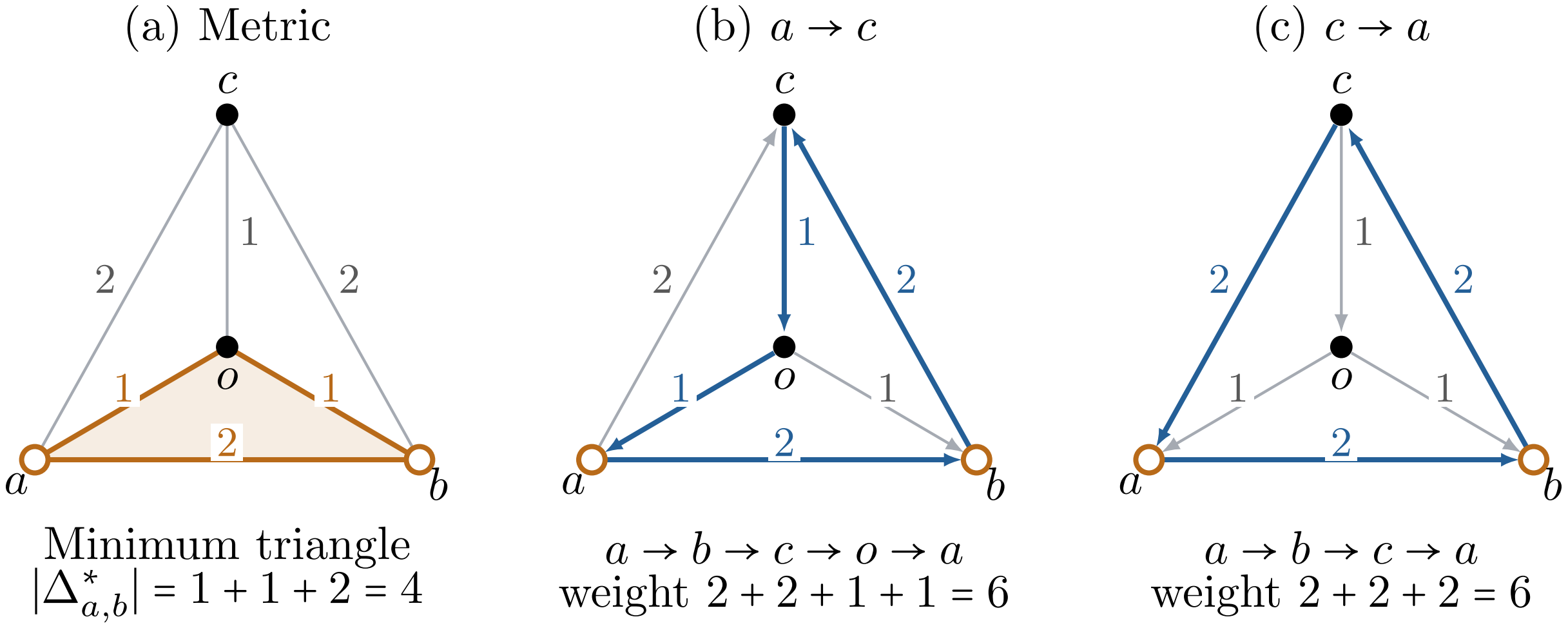

%% file: Orinted-dilation-table.tex
\begin{table}[t]
\centering
\small
\renewcommand{\arraystretch}{1.15}
\begin{tabularx}{\linewidth}{@{}lccX@{}}
\toprule
Setting
& Oriented dilation
& Number of arcs
& Reference \\
\midrule

\shortstack[l]{General metrics\\(tournaments)}
& $\ge 3/2$
& $\binom{n}{2}$
& \cite{buchin-et-al-eurocg24} (Lower bound)\\

& $\le 2$
& $\binom{n}{2}$
& \cite{oriented-spanners-esa23} \\

& $\le 5/3$
& $\binom{n}{2}$
& \cite{sparse-oriented-spanners-esa26} \\

& $\le 3/2$
& $\binom{n}{2}$
& Theorem~\ref{thm:tournament-three-halves} \\

\midrule

General metrics
& $\le 3k-\frac32$
& $O(n^{1+1/k})$
& Corollary~\ref{cor:general-metric-spanners} \\

\midrule

Doubling dimension $D$

& $\le 5/3+\varepsilon$
& $(1/\varepsilon)^{O(D)}n$
& \cite{sparse-oriented-spanners-esa26} \\

& $\le 3/2+\varepsilon$
& $(1/\varepsilon)^{O(D)}n$
& Corollary~\ref{cor:doubling-metric-spanners} \\

\midrule

Euclidean $\mathbb{R}^d$, $d\ge2$
& $\ge 2\sqrt{3}-2$
& $\binom{n}{2}$
& \cite{oriented-spanners-esa23} (Lower bound)\\

& $\le 2+\varepsilon$
& $O(\varepsilon^{-d}n)$
& \cite{computing-oriented-spanners-socg25} \\

& $\le 5/3+\varepsilon$
& $O(\varepsilon^{-d}n)$
& \cite{sparse-oriented-spanners-esa26} \\

& $\le 3/2+\varepsilon$
& $O(\varepsilon^{-d}n)$
& Corollary~\ref{cor:doubling-metric-spanners} \\

\bottomrule
\end{tabularx}
\caption{Comparison of oriented dilation and arc bounds.
Here $k\ge1$ is an integer, $0<\varepsilon<1$, and the
Euclidean dimension $d$ is fixed.
Rows marked $\ge$ are lower bounds that hold even for
tournaments.
The Euclidean bounds for $5/3+\varepsilon$ and
$3/2+\varepsilon$ follow by using a Euclidean WSPD
with $O(s^d n)$ pairs~\cite{callahan-kosaraju-1995}
in the corresponding sparsification constructions.}
\label{tab:oriented-spanner-bounds}
\end{table}

%% file: Preliminaries.tex
\section{Preliminaries}
\label{sec:preliminaries}

\paragraph*{Metric spaces and weights.}
Throughout the paper, $(P,d)$ is a finite metric space on $n$ points.
For $u,v\in P$, we write $|uv|:=d(u,v)$.
Let $K_P$ denote the complete undirected graph on $P$.
Unless stated otherwise, every edge $uv$ in a graph on $P$
has weight $|uv|$.

For a walk $W=(v_0,v_1,\ldots,v_m)$, its weight is $|W|:=\sum_{i=1}^{m}|v_{i-1}v_i|$.
We denote the sequence of edges traversed by $W$ by $E(W)$,
so that $|E(W)|=m$. We use the same notation for paths and cycles.
All cycles are simple unless stated otherwise.

\paragraph*{Oriented graphs and tournaments.}
An oriented graph $\overrightarrow{G}$ on $P$ is an orientation
of a simple undirected graph on $P$.
We write $u\to v$ for an arc from $u$ to $v$.
A tournament $\overrightarrow{K}_P$ is an orientation of $K_P$.

\paragraph*{Minimum-weight triangles.}
For distinct $u,v\in P$, let $\Delta^*_{u,v}$ denote
a minimum-weight triangle containing $u$ and $v$,
with ties broken arbitrarily.
Its weight is $|\Delta^*_{u,v}| = |uv|+\min_{x\in P\setminus\{u,v\}} \bigl(|ux|+|xv|\bigr).$

\paragraph*{Shortest closed walks and witness cycles.}
For distinct $u,v\in P$, let $W_{\overrightarrow{G}}(u,v)$
denote a minimum-weight directed closed walk in
$\overrightarrow{G}$ containing both points.
We set $|W_{\overrightarrow{G}}(u,v)|=+\infty$
if no such walk exists.

A witness cycle $C_{\overrightarrow{G}}(u,v)$ for an arc
between $u$ and $v$ is a chosen directed cycle containing
that arc. A witness cycle is not required to have minimum weight.

\paragraph*{Oriented dilation and spanners.}
The oriented dilation of a pair of distinct points $u,v\in P$ is
$
    \operatorname{odil}_{\overrightarrow{G}}(u,v)
    :=
    \frac{|W_{\overrightarrow{G}}(u,v)|}
         {|\Delta^*_{u,v}|}.
$
The oriented dilation of $\overrightarrow{G}$ is
    $\operatorname{odil}(\overrightarrow{G})
    :=
    \max_{\substack{u,v\in P\\u\ne v}}
    \operatorname{odil}_{\overrightarrow{G}}(u,v).$
For $t\ge1$, we call $\overrightarrow{G}$ an oriented
$t$-spanner of $(P,d)$ if
$\operatorname{odil}(\overrightarrow{G})\le t$.

\paragraph*{Undirected spanners.}
Let $F$ be a connected undirected graph with positive edge weights.
We denote the shortest-path distance between $u$ and $v$
in $F$ by $\operatorname{dist}_F(u,v)$.
For $s\ge1$, a spanning subgraph $H\subseteq F$, with edge
weights inherited from $F$, is an undirected $s$-spanner
of $F$ if
$
    \operatorname{dist}_H(u,v)
    \le
    s\,\operatorname{dist}_F(u,v)
    \qquad
    \text{for all }u,v\in V(F).
$
An undirected $s$-spanner of $(P,d)$ is an $s$-spanner of $K_P$.

%% file: Optimal-Tournament-Dilation.tex
\section{Optimal Tournament Dilation}
\label{sec:tournaments}

This section is devoted to proving \Cref{thm:tournament-three-halves}, restated below for convenience.
\tournamentthreehalves*

To construct the tournament promised by
Theorem~\ref{thm:tournament-three-halves}, we process all cycles
of $K_P$ with three or four edges, from smallest to largest weight.
For each cycle, we check whether it can be oriented cyclically
without reversing any previously assigned direction.
If so, we orient its remaining free edges accordingly;
otherwise, we skip it.
We show below that this procedure produces a tournament
satisfying the required oriented dilation bound.

\begin{algorithm}[H]
\DontPrintSemicolon
\SetAlgoNoEnd
\SetAlgoNoLine
\SetKwFor{ForEach}{for each}{do}{}
\caption{Greedy tournament orientation}
\label{alg:tournament-greedy}

\KwIn{A finite metric space $(P,d)$ with $|P|\ge 3$}
\KwOut{A tournament $\overrightarrow{K}_P$}

$A\gets\varnothing$\;
Let $\cC$ be all the cycles of $K_P$ with three or four edges\;

\ForEach{$C \in \mathcal C$ in order of nondecreasing weight}{
    \If{$C$ admits a cyclic orientation consistent with $A$}{
        Choose such an orientation $\overrightarrow{C}$\;
        $A\gets A\cup E(\overrightarrow{C})$\;
    }
}

\Return{$\overrightarrow{K}_P=(P,A)$}\;
\end{algorithm}

Ties between cycles of equal weight are broken arbitrarily, and either cyclic orientation may be chosen when both are compatible. The proof holds for all such choices, which can be made deterministically.

\paragraph*{Partial orientations and compatibility.}
A partial orientation $G$ of $K_P$ assigns directions to a subset
of its edges. An edge is \emph{free} if it has not yet been oriented.
A cycle is \emph{compatible} with $G$ if its free edges can be
oriented to make it a directed cycle while preserving the
directions already assigned by $G$.

\paragraph*{States of the scan and initial witnesses.}
For $L\ge0$, let $G_{\le L}$ denote the partial orientation
of $K_P$ after all cycles in $\mathcal C$ of weight at most $L$
have been processed.
The \emph{initial witness cycle} of an edge is the cycle being
processed when that edge is first oriented.
All assigned directions persist, so every initial witness cycle
remains directed throughout the rest of the scan.

The algorithm processes the cycles one by one, from smallest to largest weight. Consider an edge \(uv\) and the iteration in which \(\Delta^*_{u,v}\) is processed. If \(uv\) is oriented by the end of this iteration, its initial witness cycle has weight at most \(|\Delta^*_{u,v}|\), so the desired bound already holds.
Otherwise, the other two sides of the triangle must already be oriented in conflicting cyclic directions. The heavier of these sides
has an initial witness cycle of weight at most \(|\Delta^*_{u,v}|\). We use this witness to show that \(uv\) cannot remain free after all cycles of weight at most \(\frac32|\Delta^*_{u,v}|\) have been processed. The first lemma
ensures that the constructed cycle has at most four edges and therefore
appears in the scan.

\begin{claim}
\label{clm:tournament-scan}
For every $L\ge 0$, the following hold.
\begin{enumerate}
    \item Every arc of $G_{\le L}$ belongs to its initial witness cycle,
    which is directed in $G_{\le L}$ and has at most four edges and
    weight  at most $L$.
    \item Every cycle in $\mathcal C$ of weight  at most $L$ that is
    compatible with $G_{\le L}$ is directed in $G_{\le L}$.
\end{enumerate}
\end{claim}

\begin{proof}
Each arc is first oriented while completing a cycle from $\mathcal C$,
and that cycle remains directed. This proves the first property.
For the second, compatibility with $G_{\le L}$ implies compatibility
at the time the cycle was processed, since directions are never
reversed or removed. The algorithm therefore made the cycle directed
when it processed it.
\end{proof}

The algorithm orients a free edge only as part of a compatible
cycle with three or four edges.
To prove that an edge $uv$ is oriented within the required
weight bound, we therefore seek such a cycle containing $uv$.
If $uv$ remains free after its minimum-weight triangle
has been processed, we will use an initial witness cycle
of one of the other two edges to construct a directed path
between $u$ and $v$.
Closing this path through the free edge gives a compatible
cycle, but the path may have four edges, producing a cycle
with five edges that the algorithm does not process.
The following lemma shows that we can instead find a compatible
cycle containing $uv$ with at most four edges and weight
at most that of the path plus $|uv|$.
\begin{lemma}[Compatible cycles with at most four edges]
\label{lem:tournament-close-path}
Let $uv$ be free (undirected) in a partial orientation $G$ of $K_P$.
If $G$ contains a simple directed path $Q$ from $u$ to $v$ with at most
four edges, then there is a compatible simple cycle $C$ through $uv$
such that $|E(C)|\le 4$ and $|C|\le |Q|+|uv|$.
\end{lemma}

\input{lemma-1-cases}

\begin{proof}
Since $uv$ is free, $Q$ has at least two edges.
If $Q$ has two or three edges, close it with $v\to u$.
Otherwise, write $Q$ as $u\to a\to b\to c\to v$.

If the chord $ub$ is free or points from $u$ to $b$, shortcut
$u\to a\to b$ by $u\to b$ and close with $v\to u$;
see Figure~\ref{fig:short-path-cases}(a).
Otherwise, $b\to u$ is already present.
If $bv$ is free or points from $b$ to $v$, shortcut
$b\to c\to v$ by $b\to v$ and close with $v\to u$;
see Figure~\ref{fig:short-path-cases}(b).
Either shortcut gives a compatible four-edge cycle, and the triangle
inequality bounds its weight  by $|Q|+|uv|$.

If neither shortcut is compatible, the chords point as $v\to b\to u$.
Closing this two-edge path with $u\to v$ gives a compatible triangle;
see Figure~\ref{fig:short-path-cases}(c).
By the triangle inequality, $|vb|+|bu|\le |Q|$, so the same
weight bound holds.
\end{proof}

We now bound how long an edge can remain free during the scan.
The following lemma shows that each edge $uv$ is oriented by the
time all cycles of weight at most $\frac32|\Delta^*_{u,v}|$ have
been processed. Together with Claim~\ref{clm:tournament-scan},
this guarantees that the output is a tournament of oriented
dilation at most $3/2$, with witness cycles containing at most
four edges.
\begin{lemma}
\label{lem:tournament-threshold}
For every edge $uv$ of $K_P$, its direction is assigned in
$G_{\le \frac32|\Delta^*_{u,v}|}$.
\end{lemma}

\begin{proof}
Suppose, for a contradiction, that $uv$ is free in
$G_{\le \frac32|\Delta^*_{u,v}|}$, and let $w$ be the third
vertex of $\Delta^*_{u,v}$.
Since the algorithm did not orient $uv$ when processing
$\Delta^*_{u,v}$, the edges $uw$ and $vw$ must have been
oriented both toward $w$ or both away from $w$.
Without loss of generality, assume that $|vw|\ge |uw|$
and that these arcs are $u\to w$ and $v\to w$.

Let $Q$ be the initial witness cycle of $v\to w$;
see Figure~\ref{fig:blocked-triangle-witness} for the cases
in which $Q$ has three or four edges.
By Claim~\ref{clm:tournament-scan}, $Q$ has at most four
edges and $|Q|\le|\Delta^*_{u,v}|$.

Since $Q$ has at most four edges, removing $v\to w$
leaves a directed path from $w$ to $v$ with at most three edges.
Together with the arc $u\to w$, this gives a directed walk
from $u$ to $v$ with at most four edges.
Thus, there exists a simple directed path $R$ from $u$ to $v$
with at most four edges and
\[
    |R|\le |uw|+|Q|-|vw|.
\]
Applying Lemma~\ref{lem:tournament-close-path} in
$G_{\le \frac32|\Delta^*_{u,v}|}$ yields a compatible cycle $C$ containing $uv$,
with at most four edges and
\[
    |C|
    \le |R|+|uv|
    \le |Q|+|\Delta^*_{u,v}|-2|vw|.
\]
By the triangle inequality and the assumption $|vw|\ge|uw|$,
\[
    |\Delta^*_{u,v}|
    \le 2\bigl(|uw|+|vw|\bigr)
    \le 4|vw|.
\]
Together with $|Q|\le|\Delta^*_{u,v}|$, this gives
\[
    |C|
    \le 2|\Delta^*_{u,v}|-2|vw|
    \le \frac32|\Delta^*_{u,v}|.
\]

Since $C$ has at most four edges, is compatible with
$G_{\le \frac32|\Delta^*_{u,v}|}$, and has weight at most
$\frac32|\Delta^*_{u,v}|$, Claim~\ref{clm:tournament-scan}
implies that $C$ is already directed in this partial orientation.
This contradicts the assumption that $uv$ is free.
\end{proof}

\input{lemma-2-witness-triangle}

\begin{proof}[Proof of Theorem~\ref{thm:tournament-three-halves}]
By Lemma~\ref{lem:tournament-threshold}, every edge is oriented
by the end of the scan, so the output is a tournament.
Moreover, this lemma and Claim~\ref{clm:tournament-scan} imply
that the initial witness cycle of each edge $uv$ has at most
four edges and weight at most $\frac32|\Delta^*_{u,v}|$.
Since assigned directions persist, these cycles remain directed
in the output, establishing the witness-cycle guarantee and
$\operatorname{odil}(\overrightarrow{K}_P)\le\frac32$.
The algorithm runs in polynomial time, since it enumerates and
sorts polynomially many cycles and processes each in constant time.
\end{proof}

%% file: lemma-1-cases.tex
\begin{figure}[htbp]
\centering

\tikzset{
    casevertex/.style={circle, fill=black, inner sep=1.5pt},
    casearc/.style={
        -{Stealth[length=2.5mm,width=1.8mm]},
        line width=0.7pt
    },
    backgroundarc/.style={casearc, draw=black!35},
    fixedarc/.style={casearc, draw=black},
    cyclearc/.style={casearc, draw=blue!70!black, line width=1pt},
    chosenarc/.style={cyclearc, dashed}
}

\newcommand{\shortpathbase}{
    \node[casevertex, label=below left:$u$]  (u) at (0,0) {};
    \node[casevertex, label=above left:$a$]  (a) at (1,1.2) {};
    \node[casevertex, label=above:$b$]       (b) at (2.5,1.8) {};
    \node[casevertex, label=above right:$c$] (c) at (4,1.2) {};
    \node[casevertex, label=below right:$v$] (v) at (5,0) {};
    \draw[backgroundarc] (u) -- (a);
    \draw[backgroundarc] (a) -- (b);
    \draw[backgroundarc] (b) -- (c);
    \draw[backgroundarc] (c) -- (v);
}

\begin{minipage}[t]{0.32\linewidth}
\centering
\begin{tikzpicture}[scale=0.70, font=\small]
    \shortpathbase
    \node[anchor=west, inner xsep=0pt] at (0,2.65) {(a)};
    \draw[chosenarc] (u) -- (b);
    \draw[cyclearc]  (b) -- (c);
    \draw[cyclearc]  (c) -- (v);
    \draw[chosenarc] (v) -- (u);
    \node[blue!70!black] at (2.5,-0.85)
        {$u\to b\to c\to v\to u$};
\end{tikzpicture}
\end{minipage}\hfill
\begin{minipage}[t]{0.32\linewidth}
\centering
\begin{tikzpicture}[scale=0.70, font=\small]
    \shortpathbase
    \node[anchor=west, inner xsep=0pt] at (0,2.65) {(b)};
    \draw[fixedarc]  (b) -- (u);
    \draw[cyclearc]  (u) -- (a);
    \draw[cyclearc]  (a) -- (b);
    \draw[chosenarc] (b) -- (v);
    \draw[chosenarc] (v) -- (u);
    \node[blue!70!black] at (2.5,-0.85)
        {$u\to a\to b\to v\to u$};
\end{tikzpicture}
\end{minipage}\hfill
\begin{minipage}[t]{0.32\linewidth}
\centering
\begin{tikzpicture}[scale=0.70, font=\small]
    \shortpathbase
    \node[anchor=west, inner xsep=0pt] at (0,2.65) {(c)};
    \draw[cyclearc]  (b) -- (u);
    \draw[cyclearc]  (v) -- (b);
    \draw[chosenarc] (u) -- (v);
    \node[blue!70!black] at (2.5,-0.85)
        {$u\to v\to b\to u$};
\end{tikzpicture}
\end{minipage}

\caption{The three cases for the four-edge path
$Q=u\to a\to b\to c\to v$.
Blue arcs form the compatible cycle $C$.
Dashed arrows show the chosen direction of the free edge $uv$
and, in (a) and (b), of a shortcut chord that is either free
or already oriented as shown. Solid arrows retain their existing
directions.}
\label{fig:short-path-cases}
\end{figure}
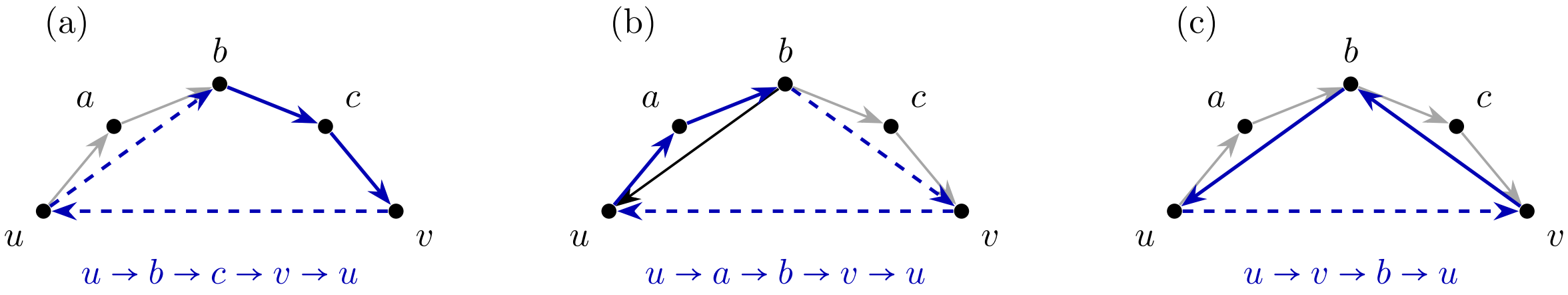

%% file: lemma-2-witness-triangle.tex
\begin{figure}[htbp]
\centering
\tikzset{
    figtwovertex/.style={circle, fill=black, inner sep=1.8pt},
    figtwooriented/.style={
        -{Stealth[length=3mm,width=2mm]},
        shorten <=2.5pt, shorten >=2.5pt,
        line width=0.8pt
    },
    figtwowitness/.style={
        figtwooriented, draw=blue!70!black, line width=1.1pt
    }
}

\begin{minipage}[t]{0.48\linewidth}
\centering
\resizebox{\linewidth}{!}{%
\begin{tikzpicture}[font=\small]
\path[use as bounding box] (-0.45,-0.88) rectangle (5.7,2.95);
\coordinate (u) at (0,0);
\coordinate (v) at (4,0);
\coordinate (w) at (1.5,2.5);
\coordinate (x) at (4.8,2.4);

\fill[black!3] (u) -- (v) -- (w) -- cycle;
\fill[blue!5] (v) -- (w) -- (x) -- cycle;

\draw[dashed, draw=black!60, line width=0.8pt] (u) -- (v);
\draw[figtwooriented] (u) -- (w);
\draw[figtwowitness] (v) -- (w);
\draw[figtwowitness] (w) -- (x);
\draw[figtwowitness] (x) -- (v);

\node[figtwovertex, label=below left:$u$] at (u) {};
\node[figtwovertex, label=below right:$v$] at (v) {};
\node[figtwovertex, label=above left:$w$] at (w) {};
\node[figtwovertex, label=above right:$x$] at (x) {};

\node at (1.65,0.86) {$\Delta^*_{u,v}$};
\node[blue!70!black] at (3.45,1.58) {$Q$};
\node at (2.6,-0.62) {(a)};
\end{tikzpicture}%
}
\end{minipage}%
\hfill
\begin{minipage}[t]{0.48\linewidth}
\centering
\resizebox{\linewidth}{!}{%
\begin{tikzpicture}[font=\small]
\path[use as bounding box] (-0.45,-0.88) rectangle (5.7,2.95);
\coordinate (u) at (0,0);
\coordinate (v) at (4,0);
\coordinate (w) at (1.5,2.5);
\coordinate (x) at (4.6,2.5);
\coordinate (y) at (5.2,1.0);

\fill[black!3] (u) -- (v) -- (w) -- cycle;
\fill[blue!5] (v) -- (w) -- (x) -- (y) -- cycle;

\draw[dashed, draw=black!60, line width=0.8pt] (u) -- (v);
\draw[figtwooriented] (u) -- (w);
\draw[figtwowitness] (v) -- (w);
\draw[figtwowitness] (w) -- (x);
\draw[figtwowitness] (x) -- (y);
\draw[figtwowitness] (y) -- (v);

\node[figtwovertex, label=below left:$u$] at (u) {};
\node[figtwovertex, label=below right:$v$] at (v) {};
\node[figtwovertex, label=above left:$w$] at (w) {};
\node[figtwovertex, label=above right:$x$] at (x) {};
\node[figtwovertex, label=right:$y$] at (y) {};

\node at (1.65,0.86) {$\Delta^*_{u,v}$};
\node[blue!70!black] at (3.65,1.58) {$Q$};
\node at (2.6,-0.62) {(b)};
\end{tikzpicture}%
}
\end{minipage}

\par\smallskip
{\small $|vw|\ge |uw| \qquad |Q|\le |\Delta^*_{u,v}|$}

\caption{The incompatible triangle $\Delta^*_{u,v}$ and an initial
witness cycle $Q$ for $v\to w$: (a) $Q=v\to w\to x\to v$;
(b) $Q=v\to w\to x\to y\to v$.
Blue arcs belong to $Q$, and the dashed edge $uv$ is free.}
\label{fig:blocked-triangle-witness}
\end{figure}
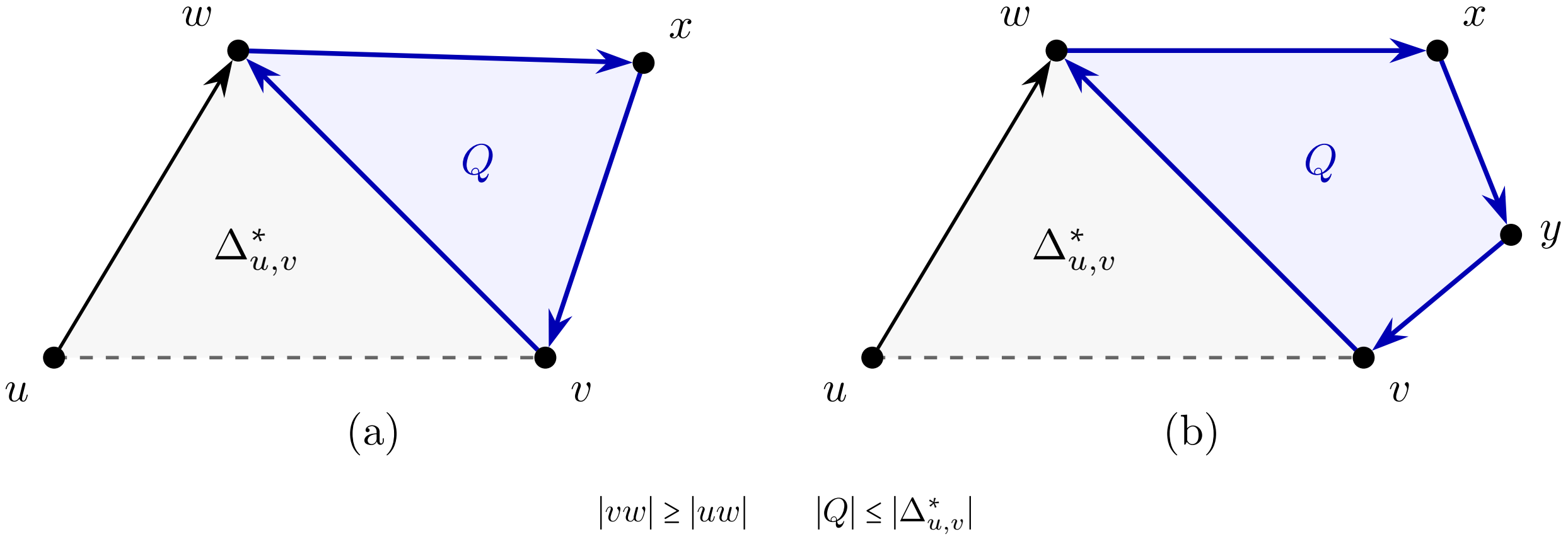

%% file: Sparse-Oriented-Spanners.tex
\section{Sparse Oriented Spanners}

\subsection{Sparsification via Undirected Spanners}
\label{subsec:undirected-to-oriented}

We give a reduction from undirected spanners to sparse oriented
spanners. The reduction selects a collection of witness cycles
from a tournament using an undirected spanner of an auxiliary
weighted graph.

Let \EMPH{$\overrightarrow{K}_P$} be a tournament on a finite metric
space $(P,d)$. Suppose that, for every pair of distinct points
$u,v\in P$, its witness cycle satisfies
\[
    \bigl|C_{\overrightarrow{K}_P}(u,v)\bigr|
    \le \alpha|\Delta^*_{u,v}|,
    \qquad
    \bigl|E(C_{\overrightarrow{K}_P}(u,v))\bigr|\le c.
\]
Define the \EMPH{triangle-weighted graph} \EMPH{$K_\Delta$}
of $(P,d)$ to be the complete undirected graph on $P$
with edge weights  $w_\Delta(uv) := |\Delta^*_{u,v}|.$
Given an undirected $s$-spanner $H$ of $K_\Delta$, we construct
an oriented graph $\overrightarrow{G}$ on $P$ by adding,
for every edge $uv\in E(H)$, all arcs of its witness cycle
$C_{\overrightarrow{K}_P}(u,v)$.
Formally,
\[
    \overrightarrow{G}
    :=
    \left(
        P,\,
        \bigcup_{uv\in E(H)}
        E\!\left(C_{\overrightarrow{K}_P}(u,v)\right)
    \right).
\]
The arcs of $\overrightarrow{G}$ retain their original metric weights.

\begin{lemma}[Sparsification via witness cycles]
\label{lem:undirected-to-oriented}
The graph $\overrightarrow{G}$ is an oriented $\alpha s$-spanner
of $(P,d)$ with at most $c|E(H)|$ arcs.
\end{lemma}

\begin{proof}
Since $\overrightarrow{G}$ is a subgraph of
$\overrightarrow{K}_P$, it is oriented. Each edge of $H$
contributes at most $c$ arcs, establishing the size bound.

Fix distinct $u,v\in P$. Since $H$ is an $s$-spanner of $K_\Delta$,
it contains a path $(u=x_0,x_1,\ldots,x_\ell=v)$ such that
\[
    \sum_{i=1}^{\ell} w_\Delta(x_{i-1}x_i)
    \le s\,w_\Delta(uv)
    = s|\Delta^*_{u,v}|.
\]
For each $i$, the cycle
$C_{\overrightarrow{K}_P}(x_{i-1},x_i)$ provides a directed
path from $x_{i-1}$ to $x_i$ and a directed path back,
whose weights sum to
$|C_{\overrightarrow{K}_P}(x_{i-1},x_i)|$.
Concatenating the forward paths in increasing order of $i$,
followed by the return paths in decreasing order, gives a
directed closed walk $W$ in $\overrightarrow{G}$ through
$u$ and $v$. Its weight satisfies
\[
    |W|
    =
    \sum_{i=1}^{\ell}
    |C_{\overrightarrow{K}_P}(x_{i-1},x_i)|
    \le
    \alpha\sum_{i=1}^{\ell}w_\Delta(x_{i-1}x_i)
    \le
    \alpha s|\Delta^*_{u,v}|.
\]
Thus $\operatorname{odil}(\overrightarrow{G})\le\alpha s$.
\end{proof}

\subsection{Oriented Spanners in General Metric Spaces}
\label{subsec:general-metrics}

Applying the classical greedy spanner construction of
Alth\"ofer \etal~\cite{althofer-et-al-1993} to the auxiliary
graph $K_\Delta$ yields the following consequence of
our reduction.

\generalmetricspanners*

\begin{proof}
Construct the tournament $\overrightarrow{K}_P$ from
Theorem~\ref{thm:tournament-three-halves} and retain its initial
witness cycles. Each such cycle has at most four edges and
weight at most $\frac32|\Delta^*_{u,v}|$ for its corresponding
pair $u,v$.

The greedy spanner construction produces an undirected
$(2k-1)$-spanner $H$ of $K_\Delta$ with $O(n^{1+1/k})$ edges.
Applying Lemma~\ref{lem:undirected-to-oriented} with
$\alpha=\frac32$, $c=4$, and $s=2k-1$ gives the claimed
dilation and size bounds.

Computing the auxiliary edge weights, constructing the greedy
spanner, and adding the selected witness cycles can all be
done deterministically in polynomial time.
\end{proof}

\paragraph*{Comparison with roundtrip spanners.}
An alternative approach is to apply a roundtrip spanner
construction directly to $\overrightarrow{K}_P$.
A roundtrip $s$-spanner is a subgraph that preserves, within
a factor of $s$, the weight of a shortest directed closed walk
through each pair of vertices.
Chechik and Lifshitz~\cite{chechik-lifshitz-2026}
construct $(2k-1)$-roundtrip spanners of arbitrary directed
graphs with nonnegative edge weights using $O(k n^{1+1/k})$
arcs in expectation.
Applied to our tournament, their construction yields an
oriented graph $\overrightarrow{H}$ satisfying
\[
    |W_{\overrightarrow{H}}(u,v)|
    \le
    (2k-1)|W_{\overrightarrow{K}_P}(u,v)|
    \le
    \frac32(2k-1)|\Delta^*_{u,v}|.
\]
Our reduction achieves the same oriented dilation with
$O(n^{1+1/k})$ arcs and a deterministic construction.
In particular, choosing $k=\lceil\log n\rceil$ yields an
oriented $O(\log n)$-spanner with $O(n)$ arcs,
compared with the $O(n\log n)$ expected-size bound
obtained via roundtrip spanners.

\subsection{Oriented Spanners in Doubling Metrics}
\label{subsec:doubling-metrics}

We use the sparsification theorem of Bhore \etal 
\cite{sparse-oriented-spanners-esa26},
which is based on a well-separated pair decomposition (WSPD).
Given a tournament whose dilation bound $t$ is witnessed,
for every pair, by a directed cycle with at most $c$ edges,
the theorem produces an oriented $(t+\varepsilon)$-spanner
with $O(cM)$ arcs, where $M$ is the number of pairs in
a sufficiently separated WSPD.

For an $n$-point metric space of constant doubling dimension $D$,
Har-Peled and Mendel~\cite{har-peled-mendel-2006} provide,
for every separation parameter $s\ge1$, an $s$-WSPD with
$M=s^{O(D)}n$ pairs.

Combining Theorem~\ref{thm:tournament-three-halves}
with the sparsification theorem of Bhore \etal  
\cite{sparse-oriented-spanners-esa26}
and standard WSPD size bounds~\cite{har-peled-mendel-2006,
callahan-kosaraju-1995} yields the following corollary.

\doublingmetricspanners*